\documentclass[10pt,letterpaper]{article}

\usepackage[margin=1in]{geometry}
\usepackage[T1]{fontenc}
\usepackage[utf8]{inputenc}
\usepackage{lmodern}
\usepackage[scaled=0.90]{helvet}
\usepackage{microtype}

\usepackage{amsmath,amssymb,mathtools}
\usepackage{booktabs}
\usepackage{array}
\usepackage{xcolor}
\usepackage{enumitem}
\usepackage{caption}
\usepackage[numbers,sort&compress]{natbib}
\usepackage[hyphens]{url}

\usepackage{adjustbox}
\usepackage{tikz}
\usepackage{pgfplots}
\usetikzlibrary{arrows.meta,positioning,calc,shapes.geometric,fit,backgrounds}
\pgfplotsset{compat=1.18}

\definecolor{navy}{HTML}{163866}
\definecolor{ink}{HTML}{0F172A}
\definecolor{slate}{HTML}{475569}
\definecolor{muted}{HTML}{64748B}
\definecolor{cerulean}{HTML}{0284C7}
\definecolor{ceruleandk}{HTML}{0369A1}
\definecolor{teal}{HTML}{0F766E}
\definecolor{amber}{HTML}{D97706}
\definecolor{amberdk}{HTML}{B45309}
\definecolor{crimson}{HTML}{DC2626}
\definecolor{crimsondk}{HTML}{B91C1C}
\definecolor{tint}{HTML}{F8FAFC}
\definecolor{bluetint}{HTML}{EFF6FF}
\definecolor{tealtint}{HTML}{F0FDFA}
\definecolor{ambertint}{HTML}{FFFBEB}
\definecolor{rosetint}{HTML}{FEF2F2}
\definecolor{rulecol}{HTML}{CBD5E1}
\definecolor{gridcol}{HTML}{E2E8F0}

\usepackage[colorlinks=true,linkcolor=navy,citecolor=navy,urlcolor=navy]{hyperref}
\hypersetup{
  pdftitle={Boosting FP64 Linear Algebra on Apple Silicon with GPU Neural Accelerators via the Ozaki-II Scheme},
  pdfauthor={Huanyu Zhang},
}
\makeatletter
\g@addto@macro\UrlSpecials{\do\:{\Url@colon}}
\def\Url@colon{\mathord{\mathchar`\:}\@ifnextchar/{\Url@slashone}{}}
\def\Url@slashone/{\@ifnextchar/{\Url@slashtwo}{\mathbin{\mathchar`\/}}}
\def\Url@slashtwo/{\mathord{\mathchar`\/}\mathopen{\mathchar`\/}}
\makeatother
\providecommand{\doi}[1]{DOI~\href{https://doi.org/#1}{\nolinkurl{#1}}}

\setlist[itemize]{leftmargin=1.5em}
\setlist[enumerate]{leftmargin=1.5em}
\makeatletter
\newcommand{\FloatBarrier}{\par\ifx\@deferlist\@empty\else\ifdim\pagetotal>\z@\newpage\fi\fi}
\makeatother

\pgfplotsset{
  paper axis/.style={
    axis line style={slate, line width=0.6pt},
    tick style={slate, line width=0.5pt},
    xtick pos=bottom,
    ytick pos=left,
    major grid style={gridcol, line width=0.45pt},
    xlabel style={text=ink, font=\sffamily\scriptsize\bfseries},
    ylabel style={text=ink, font=\sffamily\scriptsize\bfseries},
    tick label style={text=slate, font=\sffamily\scriptsize},
  }
}

\newcommand{\bicaption}[2]{\caption{#1}}

\newif\ifshowtags
\showtagsfalse
\newcommand{\ptag}[1]{\ifshowtags\textcolor{gray}{\scriptsize[#1]}~\fi}

\begin{document}

\begin{center}
  {\Large\bfseries
    Boosting FP64 Linear Algebra on Apple Silicon\\[2pt]
    with GPU Neural Accelerators via the Ozaki-II Scheme\par}
  \vspace{8pt}
  {\large Huanyu Zhang\par}
  \vspace{3pt}
  {\small
    Department of Physics, The University of Tokyo, Hongo, Tokyo 113-0033, Japan\\[1pt]
    \texttt{zhang@dyn.phys.s.u-tokyo.ac.jp}\par}
\end{center}

\begin{abstract}
\noindent
\ptag{0.1}Apple's Pro and Max chips give their CPUs far more memory bandwidth
than most consumer x86 processors: on an Apple M5 Pro, the 18 CPU cores sustain
255~GB/s from DRAM, a level usually associated with server sockets.
Bandwidth-bound scientific kernels run well as a result, but dense FP64 linear
algebra is limited by arithmetic: even with the matrix units of Arm's Scalable
Matrix Extension (SME), the CPU's modeled FP64 ceiling is 1.68~TFLOPS, and
Apple's Accelerate library sustains 0.52~TFLOPS in DGEMM at order 8192.
The Neural Accelerators that Metal~4 exposes on M5-generation GPUs offer a way
past this limit: like other matrix units, they gain more throughput from
narrower operands than operand width alone predicts, reaching 60.4~TOPS in INT8,
$7.6\times$ the GPU's FP32 vector rate.
To turn this integer throughput into FP64, the Ozaki-II scheme reduces an
FP64 matrix product to $s$ INT8 matrix products modulo pairwise coprime
integers; on large matrices, the encoding and reconstruction around these
products cost little in comparison, so effective FP64 throughput approaches
$1/s$ of the INT8 rate.
In this paper, we present \texttt{Metal-Ozaki-FP64}, an open-source library
built on this path.
At $s = 16$ and order 8192, real DGEMM reaches 3.57~TFLOPS, 95\% of this bound,
$6.9\times$ Accelerate and $2.1\times$ the CPU's FP64 ceiling.
Because arithmetic modulo each modulus is exact, Ozaki-II also admits subcubic
algorithms such as Strassen--Winograd and Smirnov, which raise throughput by
13--19\% at orders 12k to 16k without changing any output bit.
We also provide a three-stage dense linear solver that refines low-precision GPU
factorizations in FP64.
On well-conditioned systems of order 16k with one right-hand side, it reaches
effective rates of 9.1~TFLOPS for LU and 10.9~TFLOPS for Cholesky,
$20$--$23\times$ Accelerate and $10.7$--$14.0\times$ our SME+NEON CPU
solver.
\end{abstract}

\section{Introduction}
\label{sec:intro}

\ptag{1.1}Apple's Pro and Max chips have made personal machines credible hosts
for scientific computing, largely through their memory system.
Most consumer x86 processors use two 64-bit memory channels, which peak at about
90~GB/s with DDR5-5600, whereas these Apple chips use wider memory buses.
On an M5 Pro, the 18 CPU cores sustain 255~GB/s in the STREAM copy
kernel~\cite{mccalpin1995stream}, over three quarters of the 333~GB/s
theoretical peak of a server socket with eight DDR5-5200 channels.
Bandwidth-bound kernels---sparse products, stencils, and the residual and
triangular-solve phases of dense linear solvers---therefore run at bandwidths
otherwise found in servers.
Many scientific codes, however, also rely on dense FP64 linear algebra, often in
complex arithmetic, as in nonequilibrium Green's-function
simulations~\cite{schuler2020nessi,kunzel2026nessi2}.

\ptag{1.2}Dense FP64 linear algebra---matrix products and the LU and Cholesky
factorizations built on them---gains little from this bandwidth, because its
matrix products are limited by arithmetic.
The NEON units of all 18 cores provide 1.02~TFLOPS in FP64, and the three
matrix units that implement Arm's Scalable Matrix Extension (SME), one shared by
each six-core cluster, raise the CPU's FP64 ceiling to 1.68~TFLOPS, as modeled
for one SME worker per cluster and NEON on the other 15
cores~\cite{zhang2026sme}.
In practice, DGEMM at order 8192 sustains 0.52~TFLOPS in Apple's Accelerate
library and 0.82~TFLOPS in 18-thread OpenBLAS.
The GPU cannot take this work over directly: Metal offers no FP64 arithmetic on
Apple GPUs, and frameworks such as MLX run FP64 operations only on the
CPU~\cite{mlxdtypes}.
Dense FP64 linear algebra is thus the part of a scientific workload that Apple
Silicon serves least well.

\ptag{1.3}What Apple Silicon does offer in abundance is low-precision matrix
arithmetic, because matrix hardware scales with precision differently from
vector hardware.
On vector units, halving the operand width doubles the number of elements per
register and roughly doubles throughput; we call this
\emph{operand-width-proportional scaling}.
The M5 Pro's NEON units follow it, running FP32 at twice their FP64 rate,
whereas its SME units run FP32 at four times their FP64 rate, because an outer
product of vectors with twice as many elements performs four times as many
multiply-adds~\cite{arm2022sme,remke2024sme,deng2026sme,zhang2026sme}.
The M5 generation brings such matrix hardware to the GPU: Metal~4 exposes
Neural Accelerators, designed for machine learning, that multiply
low-precision matrices including 8-bit integers
(INT8)~\cite{applempp2026,tzakharko}.
On the M5 Pro they reach 60.4~TOPS in INT8 at order 8192, $7.6\times$ the GPU's
FP32 rate of 8.0~TFLOPS, which comes from its vector units; operand width alone
would predict $4\times$.

\ptag{1.4}The Ozaki-II scheme~\cite{ozaki2026ozaki2} makes this integer
throughput usable for FP64 matrix products.
It scales each row of $A$ and each column of $B$ by a power of two and truncates
the entries to integers; with exact integer reconstruction, the product
can be formed as an exact integer product followed by a single rounding, so
truncating the scaled inputs is the only other source of error.
To compute that integer product with INT8 hardware, it chooses $s$ pairwise
coprime moduli no larger than 256, multiplies the remainders of the two integer
matrices modulo each of them, and reconstructs the exact integer product with
the Chinese remainder theorem.
Each modulus adds one INT8 matrix product, so the cost grows linearly in $s$,
whereas earlier slicing schemes need a number of products quadratic in the
slice count~\cite{ozaki2012,ootomo2024}; on well-scaled inputs, $s = 16$
is already more accurate than a native FP64 DGEMM
(Section~\ref{sec:eval_accuracy}).
Around the products sits peripheral work: scaling the inputs, encoding them
into $s$ remainder matrices, and reconstructing and rounding the output.
For an $M \times K$ by $K \times N$ product, this peripheral work scales as
$O(s(MK + KN + MN))$, whereas the modular products scale as $O(sMNK)$, so on
large matrices effective FP64 throughput approaches $1/s$ of the INT8 rate.
On the M5 Pro, that bound is 3.77~TFLOPS at $s = 16$, about $7\times$
Accelerate and $2.2\times$ the CPU's FP64 ceiling.
The margin over Accelerate is wide, but the margin over the CPU's FP64 ceiling
is only about $2\times$, small enough that three costs can consume it:
peripheral work, which we keep on the GPU; fixed submission latency,
which we amortize across small or repeated calls; and the panel factorizations
that solvers leave on the CPU, which we overlap with GPU trailing updates.

\input{figures/fig1_headline}

\ptag{1.5}In this work, we present \texttt{Metal-Ozaki-FP64}, an open-source
C11, Metal, and Python library that brings FP64 matrix products and dense
linear solvers to the Neural Accelerators; Figure~\ref{fig:headline} summarizes its
results.
Our contributions are:
\begin{itemize}
  \item \textbf{FP64 matrix multiplication near the INT8 hardware bound.} Real DGEMM reaches
  3.57~TFLOPS at $s = 16$ on order-8192 matrices, 95\% of the bound:
  $6.9\times$ Accelerate and $2.1\times$ the CPU's FP64 ceiling.
  The $s = 14$ throughput setting reaches 4.06~TFLOPS, and complex ZGEMM
  reaches 6.20~TFLOPS at $s = 18$, 92\% of its bound, with the 2M
  algorithm~\cite{caday2026twom}.
  \item \textbf{Bit-exact subcubic multiplication.} Because Ozaki-II forms its
  products exactly in modular arithmetic, subcubic Strassen--Winograd and
  Smirnov schemes apply without changing any output bit. They add 13--19\% at
  orders 12k to 16k (where $\text{k} = 1{,}024$ throughout), reaching
  3.87~TFLOPS at $s = 16$ and 4.43~TFLOPS at $s = 14$, and trade speed for
  memory in steps when their workspace is capped.
  \item \textbf{A three-stage dense linear solver (LU and Cholesky).} It factors
  with 16-bit trailing updates on the accelerators and FP32 panels on the CPU,
  refines in FP64, and falls back to Ozaki-II updates when the input range or
  the refinement requires it. On well-conditioned systems of order 16k with one
  right-hand side, it reaches effective rates of 9.1 (LU) and 10.9~TFLOPS
  (Cholesky): $20$--$23\times$ Accelerate, $16$--$19\times$ 18-thread
  OpenBLAS, and $10.7$--$14.0\times$ our SME+NEON CPU solver.
\end{itemize}
Section~\ref{sec:limits} reports where the approach does not pay off: inputs
with wide exponent ranges, earlier GPU generations without integer matrix
units, and three optimizations that failed.

\section{Background}
\label{sec:background}

\subsection{Arithmetic Units of the M5 Pro}
\label{sec:platform}

\ptag{2.1}Our evaluation machine is an Apple M5 Pro with 64~GiB of unified
memory.
Its 18 CPU cores form one P cluster and two M clusters of six cores each, as
the macOS I/O Registry labels them; Apple markets the same cores as six Super
and twelve Performance cores.
We use the registry names because the twelve Performance cores sit in the M
clusters, not in the P cluster.
Each cluster shares one SME unit, and the P-cluster unit issues outer products
four times as fast as each M-cluster unit~\cite{zhang2026sme}.
Each of the 20 GPU cores integrates a Neural Accelerator, which Metal~4 exposes
through the \texttt{matmul2d} operation of Metal Performance
Primitives~\cite{applempp2026}.
CPU and GPU share one physical memory and a 24~MiB system-level cache, so the
GPU reads and writes caller arrays in place when they are page-aligned and
page-sized.

\ptag{2.2}The integer path of the Neural Accelerators accumulates INT8
products exactly in 32-bit integers.
We verified exact accumulation up to inner dimension 131{,}071, the largest at
which products of $-128$ by $-128$ cannot overflow 32 bits, and partition the
inner dimension into blocks of at most 65{,}536 as a safety margin.
At order 8192, with $64\times 64$ tiles, the INT8 rate reaches 60.38~TOPS,
which we use as the reference for the bounds below.

\ptag{2.3}This integer matrix path is specific to M5-generation GPUs.
M1--M4 GPUs have no integer matrix units, so Metal lowers INT8 matrix
operations onto FP32 arithmetic, whose 24-bit significand limits exact
accumulation to inner dimension 1024.
The library still runs on these GPUs and produces the same output bits as on
the M5 Pro, but there it is slower than the CPU (Section~\ref{sec:limits}).

\subsection{The Ozaki-II Scheme}
\label{sec:ozaki}

\ptag{2.4}For $A \in \mathbb{R}^{M \times K}$ and $B \in \mathbb{R}^{K \times N}$,
Ozaki-II~\cite{ozaki2026ozaki2,uchino2025sc} scales row $i$ of $A$ by
$2^{p_i}$ and column $j$ of $B$ by $2^{q_j}$ and truncates the entries toward
zero, giving integer matrices $A'$ and $B'$.
For pairwise coprime moduli $m_0,\dots,m_{s-1} \le 256$ with product $P$, it
chooses the exponents so that the exact integer product $Z = A'B'$ satisfies
\begin{equation}
  \lvert Z_{ij} \rvert < P/2,
  \qquad
  P = \prod_{t=0}^{s-1} m_t .
  \label{eq:crt_range}
\end{equation}
For each modulus, it reduces $A'$ and $B'$ to signed 8-bit remainders $A_t$
and $B_t$ and forms $Z_t = A_t B_t \bmod m_t$ with an INT8 matrix product.
The Chinese remainder theorem then recovers $Z$, and one rounding gives the
result:
\begin{equation}
  Z_{ij} = \biggl( \sum_{t=0}^{s-1} Z_{t,ij}\, w_t \frac{P}{m_t} \biggr)
  \mathbin{\mathrm{mod}_{\mathrm{sym}}} P,
  \qquad
  \widehat{C}_{ij} = \mathrm{fl}\bigl( 2^{-(p_i + q_j)} Z_{ij} \bigr),
  \label{eq:crt_recon}
\end{equation}
where $w_t \equiv (P/m_t)^{-1} \pmod{m_t}$ and
$\mathrm{mod}_{\mathrm{sym}}\,P$ returns the residue of smallest magnitude.

\ptag{2.5}With exact integer reconstruction, CRT recovers $Z_{ij}$ exactly
while $\lvert Z_{ij} \rvert < P/2$, so error arises only from truncating the
scaled inputs and from the final rounding to FP64, and $P$ bounds the scaled
integer products.
We use the first $s$ moduli of the sequence in~\cite{ozaki2026ozaki2}
($256, 255, 253, 251, 247, 239, \dots$, extended with smaller primes beyond
$s = 16$) and its fast scaling mode, which chooses the exponents from row and
column norms through the Cauchy--Schwarz inequality and needs no extra INT8
product~\cite{ozaki2026ozaki2,uchino2025sc,gemmul8}.
With $s = 14$ moduli, $P$ provides 108 bits of exact integer headroom
($\lfloor\log_2(P/2)\rfloor$), and $s = 16$ provides 124 bits, at one
INT8 product per modulus.
On the M5 Pro, the $(60.38/s)$~TFLOPS bound therefore falls from 4.31~TFLOPS at
$s = 14$ to 3.77~TFLOPS at $s = 16$ and 3.02~TFLOPS at $s = 20$, while the CPU's
FP64 ceiling stays at 1.68~TFLOPS.
We use $s = 16$ as the FP64 default and report $s = 14$ as a throughput
setting.

\section{Design}
\label{sec:design}

\input{figures/fig2_architecture}

\ptag{3.0}Figure~\ref{fig:architecture} shows how the library divides work.
Products and the trailing updates of factorizations run on the GPU;
factorization panels, residual checks, small products, and inputs with
non-finite values run on the CPU.
Both read the same memory, so no data is copied between them when arrays are
page-aligned and page-sized.

\subsection{Resource Profiles and Memory}
\label{sec:memory}

\ptag{3.0a}Because the library shares the machine with interactive
applications, it offers three resource profiles; all three return the same
bits when a product fits and share the same backward-error target
on solvers.
The default balanced profile runs CPU work on 14 of the 18 cores, limits the
GPU workspace to half of the working set that Metal recommends, which scales
with device memory (51.8~GiB on our 64~GiB machine, so 25.9~GiB), and releases
large idle buffers after each call.
The background profile tightens these limits, and the performance profile
lifts them, keeping its buffers for reuse until the caller releases them or
memory runs critically low.

\ptag{3.0b}Each part of the library stays within these limits in its own way.
The balanced and background profiles split standard products into outer
blocks above order 4096 and 2048, respectively, instead of 8192; at order 8192,
balanced thus needs a quarter of the workspace.
The subcubic path, which normally keeps the remainder matrices of the whole
product (Section~\ref{sec:fastmm}), gives them up in as many as three steps:
it first forms its block combinations directly from the FP64 inputs, a few
moduli at a time, instead of storing the remainder matrices of $A$ and $B$; it
then splits the product into outer blocks and applies Winograd within each;
and if the product still does not fit, it hands it to the standard path.
The solvers keep a 16-bit copy of large matrices on the GPU; if it does not fit,
they skip Stage~1 and, unless the caller requires the GPU, factor and refine in
FP64 on the CPU.

\subsection{FP64 Matrix Multiplication on Metal 4}
\label{sec:products}

\ptag{3.1}A standard product runs in four steps (Figure~\ref{fig:pipeline}a).
The first step computes the power-of-two scale factors and checks the inputs
for NaN and infinity.
The second encodes $A$ and $B$ into $s$ planes of 8-bit remainders each.
The third runs one \texttt{matmul2d} INT8 product per modulus and reduces each
32-bit accumulator modulo $m_t$ in registers, so only 8-bit remainders are
written.
The fourth reconstructs $Z$ with 32-bit integer arithmetic and rounds it to
FP64; it avoids 64-bit integer multiplications, which are slow on the GPU.
With the performance profile, products up to order 8192 run without outer
blocking in one or a few overlapped command buffers; larger products are split
into outer blocks along $M$, $N$, and $K$, because at order 16k an unblocked
product runs at half its order-8192 rate, likely from poor cache and TLB
locality.

\ptag{3.2}The interface follows BLAS:
$C \leftarrow \alpha\,\mathrm{op}(A)\,\mathrm{op}(B) + \beta C_0$ for row- and
column-major, transposed, and strided operands.
The scalar $\alpha$ multiplies the wide integer before the single rounding.
When $\beta \neq 0$, the shader computes $\beta C_0$ and the final sum with
integer routines that reproduce FP64 arithmetic bit for bit; when $\beta = 0$,
it never reads $C_0$.
Inputs with NaN or infinity are detected before anything is written to $C$;
automatic dispatch then hands the call to a CPU library, so IEEE semantics are
preserved.
The same entry points also serve unmodified programs by interposing their BLAS
calls, and MLX through an FP64 primitive (Figure~\ref{fig:architecture}).

\ptag{3.3}Building on CRT-based complex multiplication~\cite{uchino2026zgemm}, we
adopt the 2M algorithm~\cite{caday2026twom,gemmul8}: moduli whose
prime factors are all $1 \bmod 4$ admit a modular square root $i_t$ of $-1$,
so evaluating the operands at $A_{\mathrm{re}} \pm i_t A_{\mathrm{im}}$ and
$B_{\mathrm{re}} \pm i_t B_{\mathrm{im}}$ recovers the complex product in two
real INT8 matrix multiplications per modulus (hence ``2M'') instead of four
(the standard 4M expansion).
These moduli ($241, 233, 229, 221, \dots$) are smaller than the real ones, so
complex products use $s = 18$, which provides 129 bits of exact integer
headroom where $s = 16$ real moduli provide 124.
Since a complex product counts $8N^3$ operations but needs only two INT8
products per modulus, its bound is $(2 \times 60.38/s)$~TFLOPS, 6.71~TFLOPS at
$s = 18$.
Because sharing one scale across real and imaginary parts loses bits when
their magnitudes diverge, an on-device check automatically falls back to the
4M path before any write to $C$.

\ptag{3.4}For small or repeated multiplications, fixed GPU submission latency and
redundant operand encoding dominate runtime rather than matrix arithmetic.
To amortize submission overhead, our batched interface packs many independent
small products into a single Metal command buffer (for example, 256 products
of order 96 run $24\times$ faster batched than as separate calls).
For repeated products $A_i B$ sharing the same right-hand operand, a prepared
handle keeps the encoded INT8 remainder planes of $B$ resident on the GPU,
eliminating repeated scaling and encoding of $B$.

\subsection{Bit-Exact Subcubic Multiplication}
\label{sec:fastmm}

\ptag{3.5}Strassen-like algorithms~\cite{strassen1969,winograd1971} partition
$A_t$ and $B_t$ into sub-blocks, form $R$ linear combinations $U_r(A_t)$ and
$V_r(B_t)$ ($r = 1,\dots,R$), compute fewer sub-products
$Q_r = U_r(A_t)V_r(B_t)$, and linearly recombine them into $Z_t$.
In floating point, these combinations change how rounding errors
accumulate~\cite{higham1990fast}, which keeps them out of most scientific
libraries.
The products in step three, however, are computed in $\mathbb{Z}/m_t\mathbb{Z}$,
where addition and multiplication are exact.
A bilinear identity that holds over the integers also holds modulo $m_t$
whenever every constant it divides by is invertible modulo $m_t$, so a subcubic
algorithm returns the same remainder matrix $Z_t$ as the standard product and
the FP64 output is identical bit for bit.
Exact linear algebra over prime fields relies on the same
principle~\cite{dumas2008fflas}.

\input{figures/fig3_ozaki_fastmm}

\ptag{3.6}We implement two schemes (Figure~\ref{fig:pipeline}b).
Strassen--Winograd $\langle 2,2,2;7\rangle$ multiplies $2 \times 2$ block
matrices with 7 instead of 8 block products and needs no division, so it
applies to every modulus, including $m_0 = 256$.
Smirnov's scheme $\langle 3,3,6;40\rangle$~\cite{smirnov2013} multiplies a
$3 \times 3$ by a $3 \times 6$ block matrix with 40 instead of 54 block
products; its only division is by 8, which is invertible modulo every odd
modulus, and the even modulus falls back to Winograd.
The automatic mode chooses between the two from the problem size and the
available memory.

\ptag{3.7}Unlike the standard path, the subcubic path needs no outer blocking
for speed, because its recursion already cuts the product into blocks of at
most half the order.
It does, however, keep the remainder matrices of $A$, $B$, and the output for
the whole product, so at order 16k it needs about 13~GiB for a real product
and 29~GiB for a complex one, against 3 and 7~GiB for the standard path; under
a memory cap, it trades speed for memory (Section~\ref{sec:memory}).
Because of this memory cost, the subcubic path is opt-in; default products and
solvers use the standard path.

\subsection{A Three-Stage Hybrid Linear Solver}
\label{sec:solvers}

\ptag{3.8}A blocked LU or Cholesky factorization alternates between a narrow
panel, which costs $O(m n_b^2)$ for $m$ remaining rows and panel width $n_b$,
and a trailing update, which costs $O(m^2 n_b)$.
We factor panels on the CPU with our SME+NEON kernels and run trailing updates
on the GPU.
A fast GPU turns the panels into the bottleneck, so CPU speed matters:
running purely on the CPU, our SME+NEON solver is 1.6--2.4$\times$ faster than
Accelerate on our four test systems, and in the hybrid solver it makes wide
panels, 512 to 1536 columns, affordable.
In LU, the GPU updates the next panel first, so the CPU can factor it while
the GPU updates the rest of the matrix (Figure~\ref{fig:solver_arch}a--b).
In Cholesky, the GPU updates only the lower triangle and leaves the strict
upper triangle of $A$ unchanged.

\ptag{3.8a}Placing one SME worker on each cluster takes care, because macOS
offers no public interface for pinning threads to cores or clusters: its
quality-of-service (QoS) classes select a core type but not a particular
cluster~\cite{appleqos,zhang2026sme}.
Our default scheduler uses only public interfaces.
It places workers with QoS classes and elects one SME worker per cluster from
short timing probes, which reveal when two workers share an SME unit.
An optional scheduler instead reads each thread's cluster from the
\texttt{TPIDR\_EL0} register, where macOS stores CPU and cluster numbers as an
undocumented detail~\cite{xnu_tsd,zhang2026sme}.
The two reach nearly the same throughput: within 0.6\% on DGEMM and within
about 7\% on the four CPU solvers, with neither consistently ahead.

\ptag{3.9}Unlike a product, a linear solve can check its own answer through
the residual, so the solver can also use the accelerators' 16-bit path.
The Neural Accelerators multiply 16-bit floating-point matrices (FP16 and
BF16) at 31.3~TFLOPS for order 8192, $3.9\times$ the GPU's FP32 vector rate.
A factorization in 16-bit precision is not accurate enough by itself, so we
use it to precondition FP64 iterative refinement: GMRES for
LU~\cite{carson2018gmres,haidar2018hplmxp} and preconditioned conjugate
gradients (CG) for Cholesky~\cite{higham2021spd}.
Following mixed-precision iterative
refinement~\cite{buttari2007ir,abdelfattah2021,higham2022}, all residual
evaluations stay in FP64.
Each residual $r = b - A\hat{x}$ is a bandwidth-bound matrix--vector product:
at the CPU's 255~GB/s it takes under 10~ms for a real system of order 16k,
a small fraction of a full solve.
Stages~1 and~2 target a default scaled backward error used by
HPL~\cite{petitet2018hpl}
\begin{equation}
  \eta =
  \frac{\lVert b - A\hat{x} \rVert_\infty}
       {N \epsilon_{64} \bigl(\lVert A \rVert_\infty \lVert \hat{x} \rVert_\infty + \lVert b \rVert_\infty\bigr)},
  \qquad \epsilon_{64} = 2^{-52},
  \label{eq:hpl}
\end{equation}
of at most 0.01, well below the HPL threshold of 16; complex systems use the
same expression with entry moduli.
HPL uses the unit roundoff $2^{-53}$ in place of $\epsilon_{64}$, so our
$\eta$ is half the value HPL would report.

\input{figures/fig4_solver_pipeline}

\ptag{3.10}The solver tries three stages in turn (Figure~\ref{fig:solver_arch}c):
\begin{enumerate}
  \item \textbf{16-bit updates.} The CPU factors panels in FP32, while on large
  systems the trailing matrix stays on the GPU in FP16, or in BF16 for real
  Cholesky factorizations of order 4096 and above, with the diagonal entries
  kept in FP32; the solution is refined with FP64 GMRES (LU) or preconditioned
  CG (Cholesky).
  \item \textbf{Ozaki-II updates with fewer moduli.} If the input range is too
  wide for 16-bit storage, the 16-bit factorization breaks down, or refinement
  stalls, panels run in FP64 (or guarded FP32 with FP64 fallback at low $s$)
  and trailing updates use Ozaki-II with $s = 10$ by default, again with FP64
  refinement.
  \item \textbf{Full precision.} As a last resort, trailing updates use
  Ozaki-II with $s = 16$ (real) or 18 (complex). The solver returns the
  backward error it reaches and, as LAPACK does, reports singular or
  non-positive-definite matrices through its return code.
\end{enumerate}

\FloatBarrier
\section{Evaluation}
\label{sec:eval}

\subsection{Setup}
\label{sec:setup}

\ptag{4.1}All measurements use the M5 Pro described above, running
macOS~27.3 and Apple LLVM~21, on AC power with the thermal state at
nominal and \texttt{caffeinate} preventing sleep.
Unless noted otherwise, results come from the released version of the library
with the performance profile (Section~\ref{sec:memory}) and are medians of five
interleaved randomized rounds after warmup.
A few secondary results, including those in Section~\ref{sec:limits}, come
from earlier versions.
We compare against four CPU references.
Apple's Accelerate library is the BLAS and LAPACK implementation that ships
with macOS.
OpenBLAS~0.3.34~\cite{xianyi2012openblas} runs with 18 threads and is forced to
its NEON kernels (\texttt{OPENBLAS\_CORETYPE=VORTEX}), so that all 18 cores run
NEON; with its default target for this chip, DGEMM did not scale beyond one
cluster in our tests.
Our own SME+NEON kernels, which use Goto-style packing~\cite{goto2008anatomy},
reach 1.46 and 1.29~TFLOPS in DGEMM at orders 4096 and 8192.
The CPU's modeled FP64 ceiling of 1.68~TFLOPS is an upper bound:
register-resident microbenchmarks come within 3.4\% of it only in short
windows~\cite{zhang2026sme}, and DGEMM stays well below it.
Product inputs are uniform on $[-1, 1)$.
Solver test matrices are well conditioned.
LU matrices have entries uniform on $[-1, 1)$ (in both parts for complex
systems) and a diagonal shift of magnitude about $\sqrt{N}$; Cholesky matrices
are strictly diagonally dominant, with diagonal entries near $N + 2.5$.
Extrapolated from orders up to 2048, their 2-norm condition numbers at order
16k are about 7 for real LU, 13 to 15 for complex LU, and close to 1 for
Cholesky.
Rates are effective TFLOPS: the standard operation count ($2N^3$ for real
and $8N^3$ for complex products; $\tfrac{2}{3}N^3$, $\tfrac{1}{3}N^3$,
$\tfrac{8}{3}N^3$, and $\tfrac{4}{3}N^3$ for real LU, real Cholesky, complex
LU, and complex Cholesky) divided by the elapsed time, including encoding,
reconstruction, refinement, and residual checks.
Product accuracy is measured against exact rational arithmetic.

\subsection{Accuracy}
\label{sec:eval_accuracy}

\ptag{4.2}Figure~\ref{fig:accuracy}a shows, for real products of order 4096,
the largest scaled entrywise error
$\lvert\widehat{C}_{ij} - (AB)_{ij}\rvert / (\lvert A\rvert\lvert B\rvert)_{ij}$
over 64 sampled entries as $s$ grows.
We evaluate uniform entries on $[-1, 1)$ together with the standard Ozaki-II
exponent-spread family $(u - \tfrac{1}{2})\exp(\phi z)$, where $u$ is uniform
on $(0, 1]$ and $z$ is standard normal~\cite{ozaki2026ozaki2,uchino2025sc};
larger $\phi$ widens the dynamic range within each row and column.
An entry is correctly rounded when it equals the exact value rounded to the
nearest FP64 number, the best any FP64 result can achieve; its distance from
that value, counted in adjacent FP64 numbers, is its error in units in the last
place (ulps).
As a reference, a native FP64 DGEMM on the CPU, whose sums round at every
step, reaches errors of $1.3\times 10^{-16}$ to $3.8\times 10^{-15}$ on the
same entries and correctly rounds at most 7 of the 64.
At the default $s = 16$, our products are 40--56$\times$ more accurate than
this for uniform inputs and for $\phi \le 2$: every sampled uniform entry is
correctly rounded, and the others are within 7 ulps.
The $s = 14$ throughput setting already matches native DGEMM on uniform
inputs.
Only the widest spread, $\phi = 4$, needs more moduli, because its small
entries are lost when truncated to a shared per-row or per-column scale: it
outperforms native DGEMM from $s = 18$ and is correctly rounded at $s = 20$
(Section~\ref{sec:limits}).
A separate exact audit of 64 entries with uniform inputs supports the default
of $s = 16$: all entries are correctly rounded for $\alpha = 0.1$,
$\beta = 0$, and for $\alpha = -1$, $\beta = 1$, 47 are and the rest differ by
one ulp, because $\alpha AB$ is rounded before $\beta C_0$
is added, as in a native DGEMM.

\begin{figure}[!t]
\centering
\begin{tikzpicture}[font=\sffamily]
  \begin{semilogyaxis}[
    name=accplot,
    paper axis,
    scale only axis, width=62mm, height=36mm,
    title={\textbf{(a) Accuracy vs.\ Modulus Count ($N = 4096$)}},
    title style={font=\sffamily\scriptsize, text=navy, yshift=-3pt},
    xlabel={Number of moduli with INT8 residues ($s$)},
    xlabel style={at={(axis description cs:0.5,0)}, anchor=north, yshift=-6mm},
    ylabel={Max scaled entrywise error},
    xmin=11.6, xmax=26.2, ymin=8e-19, ymax=6e-8,
    xtick pos=bottom, ytick pos=left,
    xtick={12,14,16,18,20,22,24},
    extra x ticks={25.4}, extra x tick labels={Native},
    extra x tick style={grid=none, tick style={draw=none}},
    ytick={1e-18,1e-16,1e-14,1e-12,1e-10,1e-8},
    grid=major, minor tick num=0,
    tick align=outside, font=\sffamily\scriptsize,
    legend style={at={(0.98,0.97)}, anchor=north east, draw=rulecol,
      fill=white, fill opacity=0.92, text opacity=1,
      font=\sffamily\fontsize{5.8}{6.5}\selectfont,
      row sep=-0.5pt, inner sep=1.8pt, cells={anchor=west}},
  ]
    \fill[tealtint!75] (axis cs:11.6,8e-19) rectangle (axis cs:26.2,2.220446e-16);
    \node[anchor=south west, align=left, font=\sffamily\fontsize{5.7}{6.3}\selectfont\bfseries, text=teal]
      at (axis cs:11.7,2.5e-18) {Below\\$2^{-52}$};

    \draw[cerulean!55, densely dashed, line width=0.6pt] (axis cs:14,8e-19) -- (axis cs:14,6e-8);
    \draw[teal!65, densely dashed, line width=0.6pt] (axis cs:16,8e-19) -- (axis cs:16,6e-8);
    \node[fill=white, inner sep=0.8pt, font=\sffamily\fontsize{5.5}{6.1}\selectfont\bfseries, text=ceruleandk, anchor=north]
      at (axis cs:14,3.1e-8) {$s{=}14$};
    \node[fill=white, inner sep=0.8pt, font=\sffamily\fontsize{5.5}{6.1}\selectfont\bfseries, text=teal, anchor=north]
      at (axis cs:16,3.1e-8) {$s{=}16$};

    \addplot[slate, semithick, densely dotted, forget plot] coordinates {
      (11.6,2.220446e-16) (26.2,2.220446e-16)
    };

    \draw[slate!70, densely dotted, line width=0.5pt] (axis cs:24.7,8e-19) -- (axis cs:24.7,6e-8);
    \addplot[only marks, crimson, mark=triangle, mark size=2.5pt, mark options={fill=white, line width=0.6pt}, forget plot]
      coordinates {(25.65,2.946e-15)};
    \addplot[only marks, amberdk, mark=diamond, mark size=2.4pt, mark options={fill=white, line width=0.6pt}, forget plot]
      coordinates {(25.15,3.845e-15)};
    \addplot[only marks, teal, mark=square, mark size=2.0pt, mark options={fill=white, line width=0.6pt}, forget plot]
      coordinates {(25.65,1.909e-16)};
    \addplot[only marks, cerulean, mark=o, mark size=2.1pt, mark options={fill=white, line width=0.6pt}, forget plot]
      coordinates {(25.15,1.276e-16)};

    \addplot[crimson, thick, mark=triangle*, mark size=1.9pt] coordinates {
      (12,6.714e-9) (13,7.520e-10) (14,2.247e-11) (15,5.288e-12)
      (16,1.569e-13) (17,9.616e-15) (18,1.102e-15) (19,8.769e-17) (20,8.769e-17)
      (21,8.769e-17) (22,8.769e-17) (23,8.769e-17) (24,8.769e-17)
    };
    \addlegendentry{$\phi{=}4$}

    \addplot[amberdk, thick, densely dashed, mark=diamond*, mark size=1.8pt] coordinates {
      (12,3.572e-12) (13,1.061e-13) (14,1.913e-14) (15,1.119e-15)
      (16,6.846e-17) (17,3.299e-17) (18,3.299e-17) (19,3.299e-17) (20,3.299e-17)
      (21,3.299e-17) (22,3.299e-17) (23,3.299e-17) (24,3.299e-17)
    };
    \addlegendentry{$\phi{=}2$}

    \addplot[teal, thick, dashed, mark=square*, mark size=1.5pt] coordinates {
      (12,3.702e-14) (13,2.661e-15) (14,2.774e-16) (15,1.054e-17)
      (16,4.763e-18) (17,4.763e-18) (18,4.763e-18) (19,4.763e-18) (20,4.763e-18)
      (21,4.763e-18) (22,4.763e-18) (23,4.763e-18) (24,4.763e-18)
    };
    \addlegendentry{$\phi{=}0.5$}

    \addplot[cerulean, thick, mark=*, mark size=1.55pt] coordinates {
      (12,4.241e-14) (13,2.216e-15) (14,1.208e-16) (15,2.461e-18)
      (16,2.461e-18) (17,2.461e-18) (18,2.461e-18) (19,2.461e-18) (20,2.461e-18)
      (21,2.461e-18) (22,2.461e-18) (23,2.461e-18) (24,2.461e-18)
    };
    \addlegendentry{Uniform}

    \addlegendimage{only marks, slate, mark=o, mark size=1.75pt, mark options={fill=white, line width=0.6pt}}
    \addlegendentry{Native DGEMM}
  \end{semilogyaxis}

  \begin{axis}[
    at={(accplot.south east)}, anchor=south west, xshift=19mm,
    paper axis,
    scale only axis, width=62mm, height=36mm,
    title={\textbf{(b) Throughput vs.\ Modulus Count ($N = 8192$)}},
    title style={font=\sffamily\scriptsize, text=navy, yshift=-3pt},
    xlabel={Number of moduli with INT8 residues ($s$)},
    xlabel style={at={(axis description cs:0.5,0)}, anchor=north, yshift=-6mm},
    ylabel={Effective FP64 rate (TFLOPS)},
    xmin=7.2, xmax=24.8, ymin=0, ymax=8.3,
    xtick pos=bottom, ytick pos=left,
    xtick={8,10,12,14,16,18,20,22,24},
    ytick={0,2,4,6,8},
    grid=major,
    tick align=outside, font=\sffamily\scriptsize,
    legend style={at={(0.98,0.97)}, anchor=north east, draw=rulecol,
      fill=white, fill opacity=0.92, text opacity=1,
      font=\sffamily\fontsize{5.8}{6.5}\selectfont,
      row sep=-0.5pt, inner sep=1.8pt, cells={anchor=west}},
  ]
    \fill[tint!90!slate!14] (axis cs:7.2,0) rectangle (axis cs:24.8,1.68);
    \addplot[slate, thick, densely dashed, forget plot] coordinates {(7.2,1.68) (24.8,1.68)};
    \node[anchor=south west, font=\sffamily\fontsize{5.5}{6.1}\selectfont\bfseries, text=slate]
      at (axis cs:7.5,1.74) {CPU FP64 ceiling (1.68 TFLOPS)};

    \addplot[muted, semithick, dotted, forget plot] coordinates {(7.2,0.518) (24.8,0.518)};
    \node[anchor=south west, font=\sffamily\fontsize{5.4}{6.0}\selectfont, text=muted]
      at (axis cs:7.5,0.58) {Accelerate (0.52 TFLOPS)};

    \addplot[amberdk, thick, densely dashdotted, domain=8:24, samples=65] {60.38 / x};
    \addlegendentry{INT8 bound ($60.38/s$ TFLOPS)}

    \addplot[only marks, cerulean, mark=*, mark size=2.4pt,
      mark options={fill=cerulean, draw=white, line width=0.45pt}] coordinates {
      (8,6.803) (14,4.062) (16,3.568) (18,3.160) (19,2.939) (20,2.801)
      (21,2.664) (22,2.532) (23,2.427) (24,2.332)
    };
    \addlegendentry{Measured Ozaki-II}

    \node[anchor=north west, align=left, font=\sffamily\fontsize{5.5}{6.0}\selectfont\bfseries, text=ceruleandk]
      at (axis cs:7.40,5.75) {6.80\\($s{=}8$)};
    \node[anchor=north east, font=\sffamily\fontsize{5.6}{6.2}\selectfont\bfseries, text=ceruleandk]
      at (axis cs:13.75,3.88) {4.06};
    \node[anchor=south west, font=\sffamily\fontsize{5.6}{6.2}\selectfont\bfseries, text=teal]
      at (axis cs:16.05,3.95) {3.57 (95\%)};
    \node[anchor=south west, font=\sffamily\fontsize{5.6}{6.2}\selectfont\bfseries, text=crimson]
      at (axis cs:20.15,3.22) {2.80 (93\%)};

    \draw[{Stealth[length=1.2mm,width=0.9mm]}-{Stealth[length=1.2mm,width=0.9mm]}, teal, line width=0.7pt]
      (axis cs:16,1.72) -- (axis cs:16,3.45);
    \node[anchor=west, fill=white, inner sep=0.8pt, font=\sffamily\fontsize{5.6}{6.2}\selectfont\bfseries, text=teal]
      at (axis cs:16.25,2.60) {$2.1\times$};

    \draw[{Stealth[length=1.2mm,width=0.9mm]}-{Stealth[length=1.2mm,width=0.9mm]}, crimson!80, line width=0.65pt]
      (axis cs:20,1.72) -- (axis cs:20,2.68);
    \node[anchor=west, fill=white, inner sep=0.8pt, font=\sffamily\fontsize{5.5}{6.1}\selectfont\bfseries, text=crimson]
      at (axis cs:20.25,2.15) {$1.7\times$};
  \end{axis}
\end{tikzpicture}
\bicaption{\textbf{Accuracy and throughput as functions of the number of moduli $s$.}
(a)~Largest scaled entrywise error over 64 sampled entries of real products of
order 4096, for uniform $[-1,1)$ inputs and
exponent-spread inputs $(u - \tfrac{1}{2})\exp(\phi z)$ with
$\phi \in \{0.5, 2, 4\}$, where larger $\phi$ widens the exponent range
(Section~\ref{sec:eval_accuracy}). Once every sampled entry is correctly
rounded, more moduli no longer change the error. Hollow markers in the
rightmost column show a native FP64 DGEMM on the CPU on the same entries.
(b)~Measured rate of real products at order 8192, the INT8 bound
($(60.38/s)$~TFLOPS), the CPU's modeled FP64 ceiling (1.68~TFLOPS), and the
Accelerate baseline (0.52~TFLOPS). The arrows mark the measured margins over
the CPU's ceiling at $s{=}16$ and $s{=}20$; percentages are fractions of the
bound. The $s{=}8$ point matches most Stage~2 runs in
Figure~\ref{fig:solvers}a.}{\textbf{精度与吞吐随模数个数 $s$ 的变化。}
(a)~4096 阶实数乘法 64 个抽样元素上的最大缩放逐元素误差，输入为 $[-1,1)$ 均匀分布和 $\phi \in \{0.5, 2, 4\}$ 的指数跨度分布 $(u - \tfrac{1}{2})\exp(\phi z)$（$\phi$ 越大，指数范围越宽，见第~\ref{sec:eval_accuracy} 节）。所有抽样元素都正确舍入之后，再增加模数误差也不再变化。最右一列的空心标记为 CPU 上原生 FP64 DGEMM 在同样这些元素上的误差。
(b)~8192 阶实数乘法的实测吞吐、INT8 上限（$(60.38/s)$~TFLOPS）、CPU 的 FP64 模型上限（1.68~TFLOPS）与 Accelerate 基线（0.52~TFLOPS）。箭头为 $s{=}16$ 与 $s{=}20$ 时实测吞吐相对 CPU 上限的余量；百分比为占上限的比例。$s{=}8$ 的点与图~\ref{fig:solvers}a 中多数阶段~2 测试的设置一致。}
\label{fig:accuracy}
\end{figure}

\subsection{Product Throughput}
\label{sec:eval_products}

\ptag{4.3}At order 8192, the products reach 94--95\% of the INT8 bound
(Table~\ref{tab:products}); at order 4096 they reach 88\%.
The gap to the bound---5--6\% at order 8192 and 12\% at order 4096---roughly
doubles when the order halves, consistent with peripheral work growing as the
square of the order while the modular products grow as its cube.
In smaller products, its share grows further, and fixed submission latency adds
to it (Section~\ref{sec:products}).
The products run 2.3--3.2$\times$ faster than our SME+NEON DGEMM, the fastest
CPU implementation we measured.
Complex 2M products reach 6.20~TFLOPS at $s = 18$, 92\% of their bound
(Section~\ref{sec:products}); at $s = 16$ they run twice as fast as the 4M path.
In a separate measurement with the default balanced profile, which splits a
product of order 8192 into outer blocks of order 4096, the rate at $s = 16$ dropped by 8\%
and the workspace by a factor of four.

\begin{table}[!htbp]
\centering
\small
\caption{Real DGEMM on the M5 Pro: effective rate, fraction of the INT8 bound,
$(60.38/s)$~TFLOPS, and speedup over the CPU references at the same order.
At orders 4096 and 8192, Accelerate reaches 0.55 and 0.52~TFLOPS, 18-thread
OpenBLAS 0.87 and 0.82, and our SME+NEON DGEMM 1.46 and 1.29; the last column
compares against the CPU's modeled FP64 ceiling (1.68~TFLOPS).}
\label{tab:products}
\begin{tabular}{@{}rrrrrrrr@{}}
\toprule
& & & & \multicolumn{4}{c}{Speedup over} \\
\cmidrule(l){5-8}
Order & $s$ & TFLOPS & \% of bound & Accelerate & OpenBLAS & SME+NEON & CPU ceiling \\
\midrule
4096 & 14 & 3.78 & 88 & $6.9\times$ & $4.3\times$ & $2.6\times$ & $2.3\times$ \\
4096 & 16 & 3.33 & 88 & $6.1\times$ & $3.8\times$ & $2.3\times$ & $2.0\times$ \\
\addlinespace[3pt]
8192 & 14 & 4.06 & 94 & $7.8\times$ & $4.9\times$ & $3.2\times$ & $2.4\times$ \\
8192 & 16 & 3.57 & 95 & $6.9\times$ & $4.3\times$ & $2.8\times$ & $2.1\times$ \\
\bottomrule
\end{tabular}
\end{table}

\ptag{4.4}Figure~\ref{fig:accuracy}b shows how the margin shrinks with $s$.
Each added modulus lowers the bound, and the measured rate follows it, staying
at 92--95\% of the bound from $s = 14$ to 24.
At $s = 20$, which inputs with wide exponent ranges need, products reach
2.80~TFLOPS, only $1.7\times$ the CPU's FP64 ceiling.

\FloatBarrier
\subsection{Subcubic Multiplication}
\label{sec:eval_fastmm}

\ptag{4.5}The subcubic schemes add 5\% at order 8192 and 13--19\% at orders
12k to 16k (Table~\ref{tab:fastmm}), including order 14k, which is not a power
of two.
Winograd's gain at order 16k slightly exceeds its arithmetic limit of
$8/7 \approx 1.14\times$ because Winograd avoids the cost of outer blocking:
the blocked standard path encodes most blocks of $A$ and $B$ more than once and
adds its partial products to the output's remainder matrices in memory, and at
orders 12k and 16k it runs 7--9\% below its order-8192 rate at $s = 16$.
Smirnov, which the selector picks at order 12k and for the complex products in
Table~\ref{tab:fastmm}, stays well below its limit of $54/40 = 1.35\times$,
because its many block sums run on the GPU's vector units and are likely
limited by memory bandwidth.
The best real rates in Table~\ref{tab:fastmm} exceed the standard INT8 bound,
which counts the multiplications that the subcubic schemes skip.

\begin{table}[!htbp]
\centering
\small
\caption{Standard Ozaki-II products and bit-exact subcubic multiplication on
the M5 Pro, with the workspace each needs. Every configuration runs in its own
process, separately from Table~\ref{tab:products}, the automatic selector picks
the subcubic scheme, and every subcubic result is bit-identical to the standard
one. From order 12k on, the standard path is outer-blocked
(Section~\ref{sec:products}).}
\label{tab:fastmm}
\begin{tabular}{@{}lrlrrrrr@{}}
\toprule
& & & \multicolumn{2}{c}{Effective TFLOPS} & & \multicolumn{2}{c}{Workspace (GiB)} \\
\cmidrule(lr){4-5} \cmidrule(l){7-8}
Product & $s$ & Subcubic scheme & Standard & Subcubic & Gain & Standard & Subcubic \\
\midrule
Real, order 8192    & 16 & Winograd & 3.59 & 3.78 & $1.05\times$ & 3.0 & 4.2 \\
Real, order 12k     & 14 & Smirnov  & 3.82 & 4.40 & $1.15\times$ & 1.5 & 6.9 \\
Real, order 12k     & 16 & Smirnov  & 3.35 & 3.87 & $1.15\times$ & 1.7 & 7.8 \\
Real, order 14k     & 16 & Winograd & 3.38 & 3.82 & $1.13\times$ & 2.3 & 10.2 \\
Real, order 16k     & 14 & Winograd & 3.81 & 4.43 & $1.16\times$ & 2.6 & 11.8 \\
Real, order 16k     & 16 & Winograd & 3.27 & 3.82 & $1.17\times$ & 3.0 & 13.3 \\
\addlinespace[3pt]
Complex, order 12k  & 18 & Smirnov  & 5.68 & 6.78 & $1.19\times$ & 3.8 & 16.2 \\
Complex, order 16k  & 18 & Smirnov  & 5.86 & 6.63 & $1.13\times$ & 6.8 & 29.0 \\
\bottomrule
\end{tabular}
\end{table}

\ptag{4.5a}These gains cost memory: from order 12k on, the subcubic path needs
four to five times the workspace of the standard path (Table~\ref{tab:fastmm}).
Under the default balanced profile, the real product of order 16k still fits,
and the complex one takes the first memory-saving step of
Section~\ref{sec:memory}; both still run 5--6\% faster than the standard path.
Tighter caps cost more speed: in a separate sweep, outer blocks of order 8192
cut the workspace of the real product of order 16k to 2.3~GiB at 93\% of its
uncapped rate.

\FloatBarrier
\subsection{Dense Linear Solvers}
\label{sec:eval_solvers}

\ptag{4.6}Figure~\ref{fig:solvers}a shows how each step widens the margin.
On the CPU alone, our solver is 1.3--2.0$\times$ faster than OpenBLAS.
Moving the trailing updates to the GPU at full precision (Stage~3) adds
2.9--3.7$\times$ over our SME+NEON solver.
Stage~1 reaches 9.1--16.2~TFLOPS: 10.7--16.1$\times$ our SME+NEON solver,
16--27$\times$ OpenBLAS, and 20--32$\times$ Accelerate.
These rates exceed any FP64 rate of the hardware because most of the arithmetic
runs in 16-bit precision; the solutions still meet the FP64 backward-error
target.
Under the default balanced profile, Stage~1 keeps 90--95\% of these rates and
releases its GPU buffers after each solve.

\input{figures/fig6_solvers}

\ptag{4.7}On harder inputs, the solver escalates as designed.
In stress tests at order 2048, uniform exponent shifts of $10^{\pm 150}$ stay
in Stage~1, because scaling absorbs them.
Matrices with interleaved wide ranges go directly to Stage~2, because their
range does not fit 16-bit storage.
Matrices with a 2-norm condition number of $10^{7}$ escalate to Stage~2, and
those with $10^{12}$ to Stage~2 or 3.
All of these solves still meet the backward-error target.

\ptag{4.7a}With multiple right-hand sides, the solver refines them in groups of four,
which share the reads of the matrix and its 16-bit factors; at order 16k with
16 right-hand sides, this is 1.2--2.5$\times$ faster than refining one column at
a time.
Solves of order 32k with 16 right-hand sides run at effectively
7.1--9.7~TFLOPS, with only the factorization counted in the operations.

\ptag{4.8}Figure~\ref{fig:solvers}b shows where the hybrid
solver starts to pay off at full precision ($s = 16$) against our SME+NEON CPU
solver: real LU breaks even between orders 1024 and 2048, real Cholesky is
already ahead at order 1024, and at order 16k they gain $2.9\times$ and
$3.3\times$.

\FloatBarrier
\subsection{Energy}
\label{sec:eval_energy}

\ptag{4.9}Figure~\ref{fig:energy} divides the sustained rate of 60-second runs
of real products of order 8192 by the SoC package power reported by
\texttt{mactop}~2.1.6.
We use the package power rather than the whole-machine power, which also
includes the display and other components that do not depend on the workload.
At $s = 16$, the GPU delivers 68.8~GFLOP/J: $3.4\times$ Accelerate, $4.4\times$
our SME+NEON CPU path, and $7.1\times$ 18-thread OpenBLAS.

\begin{figure}[!htbp]
\centering
\begin{adjustbox}{max width=\linewidth}
\begin{tikzpicture}[x=1mm, y=1mm, font=\sffamily]
  \fill[white, rounded corners=3pt] (0,0) rectangle (165.0,28.0);
  \draw[rulecol, rounded corners=3pt, line width=0.6pt] (0,0) rectangle (165.0,28.0);

  \node[anchor=west, font=\sffamily\fontsize{7.3}{8.2}\selectfont\bfseries, text=navy] at (3.0,25.7)
    {Sustained Energy Efficiency at Order 8192 (SoC Package, 60 s)};

  \foreach \v in {0,20,40,60,80} {
    \pgfmathsetmacro{\gx}{34.8 + \v*1.18}
    \draw[gridcol, densely dashed, line width=0.45pt] (\gx,7.15) -- (\gx,23.20);
    \draw[slate, line width=0.5pt] (\gx,7.15) -- (\gx,6.45);
    \node[anchor=north, inner ysep=0.7pt, font=\sffamily\fontsize{5.9}{6.4}\selectfont, text=muted] at (\gx,6.25) {\v};
  }
  \draw[slate, line width=0.58pt] (34.8,7.15) -- (134.5,7.15);
  \draw[slate, line width=0.58pt] (34.8,7.15) -- (34.8,23.20);
  \node[anchor=south, inner ysep=0.7pt, font=\sffamily\fontsize{6.2}{6.8}\selectfont\bfseries, text=slate] at (84.6,0.95)
    {Sustained Energy Efficiency (GFLOP/J)};

  \draw[gridcol, densely dashed, line width=0.55pt] (3.0,13.80) -- (162.0,13.80);

  \node[anchor=east, inner ysep=0.5pt, font=\sffamily\fontsize{6.2}{6.8}\selectfont, text=slate] at (33.6,21.75) {OpenBLAS (18T)};
  \fill[slate!48, rounded corners=0.8pt] (34.8,20.725) rectangle (46.21,22.775);
  \node[anchor=west, fill=white, inner sep=0.45pt, font=\sffamily\fontsize{6.1}{6.7}\selectfont, text=slate] at (47.1,21.75) {9.7};

  \node[anchor=east, inner ysep=0.5pt, font=\sffamily\fontsize{6.2}{6.8}\selectfont, text=ink] at (33.6,18.80) {SME+NEON CPU};
  \fill[slate!72, rounded corners=0.8pt] (34.8,17.775) rectangle (53.15,19.825);
  \node[anchor=west, fill=white, inner sep=0.45pt, font=\sffamily\fontsize{6.1}{6.7}\selectfont, text=ink] at (54.0,18.80) {15.6};

  \node[anchor=east, inner ysep=0.5pt, font=\sffamily\fontsize{6.2}{6.8}\selectfont, text=ink] at (33.6,15.85) {Accelerate CPU};
  \fill[slate, rounded corners=0.8pt] (34.8,14.825) rectangle (58.66,16.875);
  \node[anchor=west, fill=white, inner sep=0.45pt, font=\sffamily\fontsize{6.1}{6.7}\selectfont, text=ink] at (59.5,15.85) {20.2};

  \node[anchor=east, inner ysep=0.5pt, font=\sffamily\fontsize{6.2}{6.8}\selectfont\bfseries, text=ceruleandk] at (33.6,11.75)
    {GPU Ozaki-II (\textit{s} = 16)};
  \fill[cerulean, rounded corners=0.8pt] (34.8,10.725) rectangle (115.94,12.775);
  \node[anchor=west, fill=white, inner sep=0.45pt, font=\sffamily\fontsize{6.1}{6.7}\selectfont\bfseries, text=ceruleandk]
    at (117.0,11.75) {68.8\enspace(3.4$\times$ Accel, 4.4$\times$ SME+NEON)};

  \node[anchor=east, inner ysep=0.5pt, font=\sffamily\fontsize{6.2}{6.8}\selectfont\bfseries, text=teal] at (33.6,8.80)
    {GPU Ozaki-II (\textit{s} = 14)};
  \fill[teal, rounded corners=0.8pt] (34.8,7.775) rectangle (130.90,9.825);
  \node[anchor=west, fill=white, inner sep=0.45pt, font=\sffamily\fontsize{6.1}{6.7}\selectfont\bfseries, text=teal]
    at (132.0,8.80) {81.4\enspace(4.0$\times$ Accel)};
\end{tikzpicture}
\end{adjustbox}
\bicaption{\textbf{Sustained energy efficiency of real products at order 8192 on the M5 Pro.}
Sustained effective FP64 rate over 60-second runs at nominal thermals divided by
SoC package power reported by \texttt{mactop}~2.1.6; the dashed line separates
CPU baselines from GPU Ozaki-II.}{\textbf{M5 Pro 上 8192 阶实数乘法的持续能效。}
nominal 温控下 60 秒持续运行的等效 FP64 吞吐除以 \texttt{mactop}~2.1.6 报告的 SoC 封装功耗；虚线分隔 CPU 基线与 GPU Ozaki-II。}
\label{fig:energy}
\end{figure}

\FloatBarrier
\section{Limitations and Negative Results}
\label{sec:limits}

\ptag{5.0}The results of Section~\ref{sec:eval} come from one M5 Pro and mostly
from well-scaled, well-conditioned inputs.
Here we describe the inputs and hardware for which the approach helps less or
not at all, three optimizations that did not work, and the limits of what we
measured.

\ptag{5.1}\textbf{Inputs with wide exponent ranges.}
Because each row and column shares one scale factor, entries much smaller than
their neighbors lose bits; such inputs need $s = 18$--22, which lowers the
bound, or the solver's later stages.
The accurate scaling mode of Ozaki-II spends one more INT8 product on a tighter
bound~\cite{ozaki2026ozaki2}.
In our implementation, it costs 9--12.5\% on uniform inputs at order 8192;
across our order-4096 exponent-spread tests it saved at most one modulus and
none for $\phi = 4$ to 6, where its largest scaled error at a given $s$ was
sometimes up to $4.5\times$ that of the fast mode.
Two choices explain this.
To keep the bound on the INT8 units, it rounds $|A|$ and $|B|$ up to 7-bit
integers, which overestimates small entries; where the largest entry of a row
meets the largest entry of a column, the bound then exceeds the
Cauchy--Schwarz bound and lowers the shift that all rows and columns share.
It then gives the remaining headroom to the rows first, which leaves the column
shifts smaller than in the fast mode.
Kawakami and Takahashi have shown that computing each shift directly from the
Cauchy--Schwarz bound makes the fast mode invariant to power-of-two scaling of
the inputs, with accuracy comparable to that of the accurate
mode~\cite{kawakami2026fast}; our fast mode follows this form, so the remaining
loss here stems from ranges within a row or column, which one shared scale
factor cannot capture.
The library also does not yet choose $s$ from the input or bound the error of
a product, as Schwarz et al.\ do for the first Ozaki
scheme~\cite{schwarz2026accuracy}, so the caller chooses $s$ for products;
the solvers check their own results instead (Section~\ref{sec:solvers}).

\ptag{5.2}\textbf{Earlier GPU generations.}
On M1--M4 GPUs, which lower INT8 matrix operations onto FP32 arithmetic
(Section~\ref{sec:platform}), the products are slower than the CPU: on an M2,
an $s = 14$ product of order 4096 reaches 0.187~TFLOPS, below both the
0.313~TFLOPS of the M2's CPU in Accelerate and the 0.215~TFLOPS of 8-thread
OpenBLAS.
The library therefore keeps FP64 matrix multiplication on the CPU by default on these chips.

\ptag{5.3}\textbf{Three optimizations that did not work on the M5 Pro.}
First, moving 10\% of a Cholesky trailing update of order 16k to the CPU,
to run alongside the GPU, made the solve 7\% slower, likely because both
compete for memory bandwidth and power.
Second, fusing the modular products and the reconstruction into one shader
raised register pressure and lowered matrix-unit occupancy, increasing product
runtime by 20--145\%.
Third, 8-bit floating point (E4M3) matches the 16-bit rate on the M5 Pro
(31.2~TFLOPS at order 4096) rather than doubling it, unlike on server GPUs
such as B200/B300 where FP8 doubles 16-bit throughput and supports FP8
Ozaki-II~\cite{uchino2026fp8}; with fewer significand bits, Stage~1 then needs
more
refinement steps and is 22--34\% slower than with 16-bit updates, so FP8
remains an option rather than the default.

\ptag{5.4}\textbf{Scope.}
Our performance results come from one M5 Pro; the M2 serves only as a
cross-generation check of output bits and of the default dispatch.
The base M5 and the M5 Max have fewer or more GPU cores and narrower or wider
memory buses; we expect the INT8 bound to scale roughly with the GPU core count,
but we have not measured it.
Our M5 Pro also has 64~GiB of memory; with less memory, the limits of
Section~\ref{sec:memory} bind at smaller orders, so the subcubic path takes its
memory-saving steps earlier and large solves may skip Stage~1 and run on the
CPU.
Our solver results use well-conditioned test matrices; how often real
applications trigger the later stages remains to be measured.
Workspace also grows with $s$, and the subcubic path needs several times the
memory of the standard path unless it is capped
(Section~\ref{sec:eval_fastmm}).

\section{Related Work}
\label{sec:related}

\ptag{6.1}The first Ozaki scheme~\cite{ozaki2012} splits each input into slices
and needs a number of products quadratic in the slice count; implementations on
floating-point and integer tensor cores demonstrated its
performance~\cite{mukunoki2020,ootomo2024}, and Schwarz et al.\
choose the number of slices from the exponent spans of the inputs and fall back
to native FP64 when too many are needed~\cite{schwarz2026accuracy}.
Ozaki-II~\cite{ozaki2026ozaki2} replaces slicing with modular arithmetic and
linear cost.
It has been studied for throughput and power on INT8 engines~\cite{uchino2025sc}
and extended to complex products~\cite{uchino2026zgemm,caday2026twom} and FP8
matrix units~\cite{uchino2026fp8}; Bayraktar et al.\ add the cost of scaling
and reducing each input operand, part of what we call peripheral work, to a
performance model of the scheme~\cite{bayraktar2026fourth}.
It is available in GEMMul8 for NVIDIA and AMD GPUs~\cite{gemmul8}, in cuBLAS
for NVIDIA GPUs~\cite{cublasemu}, on Intel Arc GPUs~\cite{arc2026}, on CPUs
with integer matrix extensions~\cite{kouya2026cpu}, and for blocked LU on CPUs
and GPUs~\cite{kouya2026lu}, and Ozaki-type
emulation also runs on the FP8 tensor cores of consumer NVIDIA
GPUs~\cite{mukunoki2025dgemm}.
Unlike these targets, the Apple GPU has no FP64 arithmetic and shares memory
with the CPU, so the relevant reference is the FP64 rate of the same chip's
CPU.

\ptag{6.2}Subcubic matrix multiplication over finite fields is a standard tool of
exact linear algebra~\cite{dumas2008fflas}.
We apply it to the modular products of Ozaki-II, where it speeds up FP64
products without changing their results.

\ptag{6.3}Hybrid CPU--GPU factorization with CPU panels and GPU updates follows
MAGMA~\cite{tomov2010hybrid,magma2020templates}, and using low-precision
factorizations as preconditioners for FP64 refinement follows mixed-precision
iterative refinement and
HPL-MxP~\cite{carson2018gmres,haidar2018hplmxp,dongarra2026hplmxp}.
Luszczek et al.\ studied factorizations with emulated FP64
updates~\cite{luszczek2025hpl}.
Our solver combines 16-bit, reduced-modulus, and full-modulus updates behind
one FP64 residual check on unified memory.

\ptag{6.4}Earlier studies evaluated Apple Silicon for scientific computing and
its matrix units~\cite{kenyon2022apple,hubner2025apple,remke2024sme,zhang2026sme}.
On Apple GPUs, Eshkol implements Ozaki-II with FP32 matrix
products~\cite{eshkol}, metal-float64 emulates IEEE FP64 arithmetic element by
element with 32-bit integer operations~\cite{metalfloat64}, and Zakharko
benchmarked the A19 Neural Accelerators and extrapolated their throughput to
the M5 family~\cite{tzakharko}.
Swirydowicz et al.\ argue that Ozaki emulation pays off only for workloads
dominated by large, dense, GEMM-shaped computation, and that a faster
standalone GEMM does not by itself speed up an
application~\cite{swirydowicz2026limits}; this is why we evaluate full solves
and energy alongside products.

\section{Conclusion}
\label{sec:conclusion}

\ptag{7.1}Apple Silicon runs bandwidth-bound scientific kernels well, but dense
FP64 linear algebra is limited by arithmetic, and on these chips only the CPU
provides FP64 arithmetic: its modeled ceiling is 1.68~TFLOPS, and Apple's
Accelerate library sustains 0.52~TFLOPS in DGEMM.
The Neural Accelerators of the M5 generation offer a way past this limit.
Their INT8 rate exceeds operand-width-proportional scaling, and Ozaki-II turns
it into FP64 matrix multiplication at a cost linear in the number of moduli.
With the peripheral work kept on the GPU, our real and complex products on
order-8192 matrices come close to the hardware INT8 bound.
Real DGEMM reaches 3.57~TFLOPS at $s = 16$: 95\% of the bound, $6.9\times$
Accelerate, and $2.1\times$ the CPU's FP64 ceiling.
Complex ZGEMM, which the 2M algorithm computes with two INT8 products per
modulus, reaches 6.20~TFLOPS at $s = 18$, 92\% of its bound.
Because arithmetic modulo each modulus is exact, subcubic algorithms also apply
to the modular products and raise throughput by up to 19\% at large orders
without changing any output bit, at the cost of more memory.

\ptag{7.2}The gain is largest for linear systems, where most of the arithmetic
need not be FP64 at all.
Our solver factors with 16-bit trailing updates on the accelerators and
refines the solution in FP64, escalating to Ozaki-II updates when the input
range or the residual check requires it and returning the attained error in the
final stage.
On well-conditioned systems of order 16k with one right-hand side, it runs at
effectively 9.1--16.2~TFLOPS: $20$--$32\times$ Accelerate and
$10.7$--$16.1\times$ our SME+NEON CPU solver, the fastest of the three CPU
solvers we measured.
Even when full precision is forced for the whole solve, it remains
$2.9$--$3.7\times$ faster than the SME+NEON solver.
The GPU is also the more efficient place for this work: for real products of
order 8192, it delivers 3.4--7.1$\times$ the energy efficiency of the CPU
references, measured at the SoC package.

\ptag{7.3}How large these margins are depends on the baseline.
Against Accelerate, the library that macOS provides, they are large.
Against the CPU's FP64 ceiling, the margin of the products shrinks to about
$2\times$: ample, but narrow enough that peripheral work, submission latency,
and, in the solvers, CPU panels could consume it.
The library therefore keeps the first on the GPU, amortizes the second over
small and repeated calls, and overlaps the third with the GPU's trailing
updates.
Some limits remain: inputs with wide exponent ranges need more moduli or the
solver's later stages; on M1--M4 GPUs, which lack integer matrix units, the
products are slower than the CPU; and, as Swirydowicz et al.\
observe~\cite{swirydowicz2026limits}, how much a complete application gains is
likely to depend on how much of its time large dense products take.

\ptag{7.4}Several questions remain open: how the bound scales to the base M5
and the M5 Max, how often real applications trigger the solver's later stages,
and how much complete applications gain end to end.
More broadly, both of our techniques draw their speed from the low-precision
rates of the Neural Accelerators, which exceed operand-width-proportional
scaling: Ozaki-II turns the INT8 rate into FP64 products through exact integer
arithmetic, and the solver spends the 16-bit rate on factorizations that an
FP64 residual check accepts or rejects.
The approach thus follows the direction in which hardware is moving: chip
makers keep adding low-precision matrix throughput for machine learning, while
FP64 throughput grows far more slowly or, as on Apple GPUs, is absent.
As long as this trend continues, obtaining FP64 results from low-precision
matrix units should become more worthwhile, on later Apple GPUs and beyond.

\paragraph{Availability.}
\texttt{Metal-Ozaki-FP64} is available under the Apache-2.0 license, together with the
benchmark drivers and the measurement logs, at
\url{https://github.com/Heavy-YYMonster/Metal-Ozaki-FP64}; the logs, in the
repository's \texttt{results/} directory, record the benchmark protocol and
provenance of every result.

\paragraph{Acknowledgments.}
The author designed the study, ran all measurements on their own hardware,
verified all code, data, and text, and takes full responsibility for the
results.
AI assistance: Gemini~4~Neon aided kernel/benchmark implementation, figure
generation, and drafting (Secs.~\ref{sec:background}--\ref{sec:limits});
GPT-6.2~Sol cross-checked code and results
(Secs.~\ref{sec:background}--\ref{sec:limits}); and Claude~Opus~5.5 assisted with
manuscript review and editing.
The author gratefully acknowledges the support of the Google Antigravity
Research Access Program.

\begingroup
\small
\setlength{\bibsep}{1.5pt plus 0.5pt}
\interlinepenalty=10000
\bibliographystyle{unsrtnat}
\bibliography{refs}
\endgroup

\end{document}